\documentclass[aps,manuscript,aps,preprint]{revtex4}
\usepackage[T1]{fontenc}
\usepackage[utf8]{inputenc}
\usepackage{amsmath}
\usepackage{amssymb}
\usepackage{graphicx}

\makeatletter
\@ifundefined{textcolor}{}
{%
 \definecolor{BLACK}{gray}{0}
 \definecolor{WHITE}{gray}{1}
 \definecolor{RED}{rgb}{1,0,0}
 \definecolor{GREEN}{rgb}{0,1,0}
 \definecolor{BLUE}{rgb}{0,0,1}
 \definecolor{CYAN}{cmyk}{1,0,0,0}
 \definecolor{MAGENTA}{cmyk}{0,1,0,0}
 \definecolor{YELLOW}{cmyk}{0,0,1,0}
}

\usepackage{amsfonts}
\usepackage{array}
\usepackage{multirow}
\usepackage{latexsym}
\usepackage{epsfig}
\usepackage{float}
\usepackage{dsfont}

\usepackage{ragged2e}
\justifying\let\raggedright\justifying
\usepackage{caption}
\newcommand{\be}{\begin{equation}}
\newcommand{\ee}{\end{equation}}

\RequirePackage{doi}

\makeatother

\begin{document}
\title{Particle mixings in Gaussian white noise background}
\author{Andrea Addazi}
\affiliation{School of Physics and Astronomy, Anqing Normal University, Anqing
246011, China}
\affiliation{Institute of Astronomy and Astrophysics, Anqing Normal University,
Anqing 246133, China}
\affiliation{Laboratori Nazionali di Frascati INFN, Frascati, Roma, Italy}
\author{Qingyu Gan}
\affiliation{Scuola Superiore Meridionale, Via Mezzocannone 4, Napoli 80134, Italy}
\affiliation{Istituto Nazionale di Fisica Nucleare, Sezione di Napoli, Napoli,
Italy}
\begin{abstract}
In this work, we show that for a mixing system in a background field
with Gaussian white noise spectrum, the first several perturbation
orders of the conversion probability can be resummed to a closed-form
expression. We argue that this expression provides a non-perturbative
description, valid in both the weak- and strong-coupling regimes.
Applying to the ALP-photon mixing in magnetic background, we find
that it has the same form as the result obtained from domain-like
approach when the oscillation length is larger than the magnetic coherence
length. The oversimplified white-noise approximation neglects the
spatial correlations within the magnetic coherence length, and hence
fails to capture the suppression induced by rapid particle oscillations
when the oscillation length is much shorter than the magnetic coherence
length.
\end{abstract}
\maketitle

\section{Introduction}

Particle mixing refers to the phenomenon in which different particle
species can convert into one another during propagation due to their
mutual interactions. In general, such a system can be described as
an (n)-level system governed by a Schrödinger-like equation, $i\partial_{z}\Psi=H\Psi$,
where $\Psi=(a_{1},a_{2},...a_{n})^{T}$ denotes the state vector
in the interaction (flavor) basis and $H$ is an $n\times n$ effective
Hamiltonian governing the propagation of the system. The diagonal
elements of $H$ describe the corresponding interaction states, generally
receiving contributions from their masses, kinetic terms, effective
potentials, quantum correction etc. The off-diagonal elements of $H$
characterize the couplings between different interaction states, originating
from either intrinsic interactions or interactions induced by external
background. The oscillatory behavior of interaction states originates
from the mismatch between the interaction basis and the propagation
eigenstate basis, in which different eigenstates acquire distinct
propagation phases. Their coherent interference gives rise to the
oscillations of the original interaction states. A number of particle-mixing
phenomena have been extensively studied in the literature. Notable
examples include neutrino oscillations \cite{Akhmedov:1999uz} and
photon-dark photon oscillations \cite{Arias:2012az}, which arise
from the mismatch between interaction (flavor) eigenstates and mass
eigenstates. Another important class of mixing phenomena is induced
by external background fields, including axion-like particle (ALP)-photon
conversion \cite{raffelt1988mixing} and graviton-photon conversion
\cite{Ejlli:2018hke} in the presence of magnetic fields.

For the second class, the background field plays a crucial role coupling
different interaction states and enabling their conversion. The central
problem in particle-mixing systems is to determine the conversion
probability after propagation over a certain distance. For a sufficiently
short distance, the background field can be reasonably approximated
as constant, for which exact analytical solutions of the conversion
probability are generally available \cite{Ejlli:2020fpt,Dolgov:2012be}.
However, over sufficiently long distances, the spatial variation of
the background field should be taken into account, making an exact
analytical solution challenging. Two approaches are commonly adopted
to address this problem.
The first way to handle the varying background field is domain-like
approach \cite{Cillis:1996qy}. The background field is discretized
into $N$ domains, within each domain the field is nearly constant,
while random values among different domains. Physically, the particles
can coherently oscillate within each domain but loss coherence between
different domains, thus the total conversion probability is obtained
by adding classically individual probabilities of $N$ domains. Now
a problem arise that, for sufficient large $N$, the total probability
can eventually exceed unity. The reason behind is the ``classical
addition'' is only valid when back-conversion can be neglected, which
in fact becomes increasingly important as the generated particle accumulate
to around the same amount of the sourcing particle. Taking account
the back-conversion, the evolution of the mixing system should be
followed across successive domains. This has been done for ALP-photon
mixing case in ref. \cite{Csaki:2001yk,Grossman:2002by,Mirizzi:2006zy},
and they obtained a closed analytical expressions for the conversion
probability in sufficient large distance (large $N$). 

The second way to handle the varying background field is the integral
approach \cite{Mirizzi:2007hr}. It directly relates to the correlation
functions of background field. This approach is generally formulated
within perturbation theory, where the conversion probability is expanded
in powers of the mixing interaction, such as the coupling constant
and the background-field strength. One retain different perturbative
orders for different purposes. At leading order, the conversion probability
also exhibits a linear dependence on the propagation distance, analogous
to the above mentioned ``classical addition'' in domain-like approach
\cite{Addazi:2024kbq}. The higher-order contributions can also become
important in certain physical scenarios. For instance, Ref. \cite{Addazi:2026kxf}
showed that next leading order plays a dominant role in determining
the gamma ray survive probability in the presence of the extra-galactic
infrared light. This raises a natural question: can the perturbative
expansion of conversion probability be resummed into a closed-form
expression?

Finding such an expression for a general background field spectrum
seems a hard technical problem. Nevertheless, two observations motivates us to investigate
this possibility. First, a varying random field can be modeled through
a discretized domain-like configuration, while the coarse-grained
description over a large amount of domains can be approximated by
a Gaussian white noise field. Second, thanks to its Dirac-delta correlation function and the Wick theorem, the Gaussian white noise spectrum can simplify the multiple integrals that arise at high perturbative orders.
We perform the calculation up to 6 or 8 orders, and indeed we find
that the perturbative series can be resummed into a closed-form expression.
This matches, as expected, the result from the domain-like approach.

\section{Two-particle mixing}

The dynamics of two level system composing particle fields $a$ and
$b$ traveling along the z-direction with a transverse background
field $B(z)$ is given by 
\begin{eqnarray}
i\frac{d}{dz}\left(\begin{array}{c}
a(z)\\
b(z)
\end{array}\right) & = & \left(H_{0}+V(z)\right)\left(\begin{array}{c}
a(z)\\
b(z)
\end{array}\right)\label{eq:mixing-a-b}
\end{eqnarray}
with
\begin{eqnarray}
H_{0}=\left(\begin{array}{cc}
\varDelta_{a}\qquad & 0\\
0 & \varDelta_{b}
\end{array}\right) & ,\qquad & V(z)=\left(\begin{array}{cc}
0\qquad & B(z)\\
B(z) & 0
\end{array}\right),
\end{eqnarray}
where $\varDelta_{a,b}$ are z-independent real quantities, and $B(z)$
is z-dependent real quantity. Define conversion matrix $U$ as $\left(a(z),b(z)\right)^{T}=U(z)\left(a(0),b(0)\right)$,
we can rewrite Eq. \ref{eq:mixing-a-b} as
\begin{eqnarray}
i\frac{d}{dz}U(z) & = & \left(H_{0}+V(z)\right)U(z).
\end{eqnarray}
Introducing the new conversion matrix $U(z)=e^{-iH_{0}z}\widetilde{U}(z)$,
then we obtain
\begin{eqnarray}
i\frac{d}{dz}\widetilde{U}(z) & = & \widetilde{V}(z)\widetilde{U}(z),
\end{eqnarray}
with
\begin{eqnarray}
\widetilde{V}(z) & = & e^{iH_{0}z}V(z)e^{-iH_{0}z}=\left(\begin{array}{cc}
0\qquad & B(z)e^{iAz}\\
B(z)e^{-iAz} & 0
\end{array}\right),\label{eq:ab V}
\end{eqnarray}
where $A=\varDelta_{a}-\varDelta_{b}$. The initial condition $U(0)=I_{2\times2}$
corresponds to $\widetilde{U}(0)=I_{2\times2}$. The probability for
particle $a$ converting to $b$ is given by the off-diagonal component
of the conversion matrix. It is easy to find that conversion probability
is
\begin{eqnarray}
\mathcal{P}_{a\leftrightarrow b} & = & U_{12}U_{12}^{*}=\widetilde{U}_{12}\widetilde{U}_{12}^{*}.\label{eq:ab pro}
\end{eqnarray}

We consider a Gaussian white noise spectrum of background field with
the 2-pint correlation function given by a Dirac-Delta function
\begin{eqnarray}
\left\langle B(z_{1})B(z_{2})\right\rangle  & = & B_{rms}^{2}\delta(z_{1}-z_{2})L.\label{eq:B correl}
\end{eqnarray}
Here root mean square $B_{rms}^{2}$ characterize the average strength
of stochastic background. To match the dimension of $\delta$-function,
a length dimensional quantity $L$ is introduced. Ideal mathematical
white noise has a correlation length of zero, whereas $L$ is the
correlation length (or called integral scale) of the underlying physical
background field before the delta-function approximation is applied.
It marks the microscopic scale below which the white-noise formula
breaks down. By Wick theorem, the Gaussian random field indicates
a decomposition of $2n$-point correlation function to the product
of the 2-point function as
\begin{eqnarray}
\left\langle B(z_{1})B(z_{2})...B(z_{2n})\right\rangle  & = & \underset{all\;pairs}{\sum}\underset{(i,j)}{\prod}\left\langle B(z_{i})B(z_{j})\right\rangle .\label{eq:wick theo}
\end{eqnarray}

Performing integral perturbation approach, the solution of $\widetilde{U}(z)$
can be written in the Dyson series 
\begin{eqnarray}
\widetilde{U}(z) & = & I+(-i)\int_{0}^{z}dz_{1}\widetilde{V}(z_{1})+(-i)^{2}\int_{0}^{z}dz_{1}\int_{0}^{z_{1}}dz_{2}\widetilde{V}(z_{1})\widetilde{V}(z_{2})\nonumber \\
 &  & +(-i)^{3}\int_{0}^{z}dz_{1}\int_{0}^{z_{1}}dz_{2}\int_{0}^{z_{2}}dz_{3}\widetilde{V}(z_{1})\widetilde{V}(z_{2})\widetilde{V}(z_{3})+......\label{eq:U-dyson}
\end{eqnarray}
From it we can read the off-diagnal $\widetilde{U}_{12}$, and obtain
the conversion probability order by order. We expand the conversion
probability up to $\sim B_{rms}^{8}$ order and obtain (see Appendix
A for detailed derivation)
\begin{eqnarray}
\left\langle \mathcal{P}_{a\leftrightarrow b}(z)\right\rangle  & = & LB_{rms}^{2}z-L^{2}B_{rms}^{4}z^{2}+\frac{2}{3}L^{3}B_{rms}^{6}z^{3}-\frac{1}{3}L^{4}B_{rms}^{8}z^{4}+o(B_{rms}^{8}).\label{eq:ab con expansion}
\end{eqnarray}
We found that Eq. (\ref{eq:ab con expansion}) is exactly the same
as the Taylor expansion series of 
\begin{eqnarray}
\left\langle \mathcal{P}_{a\leftrightarrow b}(z)\right\rangle  & = & \frac{1}{2}-\frac{1}{2}e^{-2B_{rms}^{2}Lz}\label{eq:ab con}
\end{eqnarray}
with the order parameter $B_{rms}^{2}$. We claim that Eq. (\ref{eq:ab con})
is the non-perturbative expression of the conversion probability between
particle $a$ and $b$ after traveling distance $z$ in the presence
of a Gaussian white noise background field, for both weak and strong
background field $B_{rms}$. As generic prediction, in sufficient
large traversed distance, the mixing system is equilibrated between
two particles $a$ and $b$, rendering an average conversion probability
$1/2$. Moreover, it is worth to mention that the conversion probability
is independent of particle mass terms $A=\varDelta_{a}-\varDelta_{b}$
due to the $\delta$-function of correlation (see Appendix A). As
we will see in next section, the disappearance of $A$ in white noise
background indicate a lose of particle oscillation within distance
smaller than $L$. In physical setup, the particles $a$ and $b$
can be axion, graviton and photon (if one omit the polarization index),
and $B_{rms}$ can be the magnetic field background. 

\section{ALP-photon mixing}

In last section, we obtain the average conversion probability in general
two level mixing system. In this section we apply it to the ALP-photon
mixing. A slight difference is that we need to consider the matrix
equation in dimension 3$\times$3 for the ALP-photon conversion scenario.
The transformation matrix $U(z)$ given by $\left(a(z),\mathcal{A}_{x}(z),\mathcal{A}_{y}(z)\right)^{T}=U(z)\left(a(0),\mathcal{A}_{x}(0),\mathcal{A}_{y}(0)\right)^{T}$,
evolves as 
\begin{eqnarray}
i\frac{d}{dz}U(z) & = & \left(H_{0}+V(z)\right)U(z)\label{eq:axion eom}
\end{eqnarray}
with
\begin{eqnarray}
H_{0} & = & \left(\begin{array}{ccc}
\omega+\varDelta_{ALP}\; & 0\; & 0\\
0 & \omega+\varDelta_{\gamma} & 0\\
0 & 0 & \omega+\varDelta_{\gamma}
\end{array}\right),\hfill V(z)=\left(\begin{array}{ccc}
0\qquad & g_{a\gamma}B_{x}(z)\qquad & g_{a\gamma}B_{y}(z)\\
g_{a\gamma}B_{x}(z) & 0 & 0\\
g_{a\gamma}B_{y}(z) & 0 & 0
\end{array}\right),
\end{eqnarray}
where $g_{a\gamma}$ is the axion-photon coupling, $B_{x,y}$ the
$x/y$- component of magnetic field. The mass terms $\varDelta_{ALP}=-\frac{m_{a}^{2}}{2\omega}$
and $\varDelta_{\gamma}=-\frac{\omega_{pl}^{2}}{2\omega}$ with ALP
mass $m_{a}$ and plasma frequency $\omega_{pl}$. Same as the previous
section, we introduce a new conversion matrix $\widetilde{U}(z)=e^{iH_{0}z}U(z)$,
and $\widetilde{V}(z)=e^{iH_{0}z}V(z)e^{-iH_{0}z}$. Assuming the
unpolarized source of photon, the conversion probability from the
photon to axion is
\begin{eqnarray}
\mathcal{P}_{\gamma\rightarrow ALP} & = & \frac{1}{2}\left(|\widetilde{U}_{12}|^{2}+|\widetilde{U}_{13}|^{2}\right),
\end{eqnarray}
The correlation function of a Gaussian white noise magnetic field
is 
\begin{eqnarray}
\left\langle B_{x}(z_{1})B_{x}(z_{2})\right\rangle  & = & \frac{1}{3}B_{rms}^{2}\delta(z_{1}-z_{2})L,\nonumber \\
\left\langle B_{y}(z_{1})B_{y}(z_{2})\right\rangle  & = & \frac{1}{3}B_{rms}^{2}\delta(z_{1}-z_{2})L,\nonumber \\
\left\langle B_{x}(z_{1})B_{y}(z_{2})\right\rangle  & = & 0,
\end{eqnarray}
where the factor $1/3$ originates from the average of the 3-dimensional
space. The solution of $\widetilde{U}$ is the same as Eq. (\ref{eq:U-dyson}).
We compute the conversion probability up to $\sim g_{a\gamma}^{6}B_{rms}^{6}$
order as (see Appendix A for detailed derivation)
\begin{eqnarray}
\left\langle \mathcal{P}_{\gamma\rightarrow ALP}(z)\right\rangle  & = & \frac{1}{3}g_{a\gamma}^{2}B_{rms}^{2}Lz-\frac{1}{6}g_{a\gamma}^{4}B_{rms}^{4}L^{2}z^{2}+\frac{1}{18}g_{a\gamma}^{6}B_{rms}^{6}L^{3}z^{3}+o(g_{a\gamma}^{8}B_{rms}^{8}),\label{eq:axion expan}
\end{eqnarray}
which matches the Taylor expansion of 
\begin{eqnarray}
\left\langle \mathcal{P}_{\gamma\rightarrow ALP}(z)\right\rangle  & = & \frac{1}{3}\left(1-e^{-g_{a\gamma}^{2}B_{rms}^{2}Lz}\right).\label{eq:axion Non-pert claim}
\end{eqnarray}
Therefore, we claim that Eq. (\ref{eq:axion Non-pert claim}) is the
non-perturbative expression of the probability converting from photon
to axion in the presence of a Gaussian white noise background field,
regardless of weak or strong coupling $g_{a\gamma}$ (or equivalently
$g_{a\gamma}B$, because they appear always in the product). 

Now let us compare our results with the one obtained from the domain-like
approach. The domain-like treatment on the varying magnetic field
is to discrete the space into many domains along the traveling direction,
with each size $L_{dom}$ same as the coherent length of magnetic
field $L_{dom}=\lambda_{B}$. The magnetic field is approximated to
be constant in each single domain, whereas its direction varies randomly
in different domains. In ref. \cite{Csaki:2001yk,Grossman:2002by},
a non-perturbative formula of ALP-photon conversion in random varying
magnetic field is obtained 
\begin{eqnarray}
\left\langle \mathcal{P}_{\gamma\rightarrow ALP}(z)\right\rangle  & = & \frac{1}{3}\left(1-e^{-\frac{3}{2}g_{a\gamma}^{2}B^{2}L_{dom}z}\right),\label{eq:Grossma-result}
\end{eqnarray}
where $B$ is the magnetic strength in each domain. The above formula
is derived under three assumptions: the domain numbers is much larger
than one, the domain size is smaller than the oscillation length $L_{dom}\ll l_{osc}$,
and conversion probability between ALP and the photon state paralleling
to the transverse magnetic field direction in each domain $P_{dom}\ll1$.
Equivalently, it assumes conversion probability in each domain is
$P_{dom}=g^{2}B^{2}L_{dom}^{2}\ll1$. In ref. \cite{Mirizzi:2006zy},
one of three assumptions $L_{dom}\ll l_{osc}$ is relaxed, and generalize
to involve mass terms $\varDelta_{ALP,\gamma}$ as
\begin{eqnarray}
\left\langle \mathcal{P}_{\gamma\rightarrow ALP}(z)\right\rangle  & = & \frac{1}{3}\left(1-e^{-\frac{3P_{dom}z}{2L_{dom}}}\right),\label{eq:general-result}
\end{eqnarray}
where $P_{dom}=g_{a\gamma}^{2}B^{2}l_{osc}^{2}\textrm{sin}^{2}\left(L_{dom}/l_{osc}\right)$
with oscillation length $l_{osc}=2/\sqrt{A^{2}+4\left(gB_{rms}\right)^{2}}$
and $A=\varDelta_{\gamma}-\varDelta_{ALP}$. When $l_{osc}\gg L_{dom}$,
the conversion probability inside a single domain becomes $P_{dom}\simeq g^{2}B^{2}L_{dom}^{2}$,
and hence Eq. \ref{eq:general-result} reduces to Eq. \ref{eq:Grossma-result}. 

Note that above two Eqs. (\ref{eq:general-result}- \ref{eq:Grossma-result})
only hold at $P_{dom}\ll1$. When $P_{dom}$ becomes larger approaching
order of unity, it is suggested in ref. \cite{Avgoustidis:2010ju}
that one should replace $3P_{dom}/2\rightarrow-\textrm{ln}\left(1-3P_{dom}/2\right)$.
We are not sure if this substitution is correct because logarithm
function is not well-defined when $P_{dom}>2/3$. One might argue
$P_{dom}$ oscillates when it is saturate to $1$, thus the average
probability would not be larger than $1/2$. Nevertheless, in most
physical cases of interesting, the conversion probability within one
single domain is much suppressed, validating Eqs. (\ref{eq:Grossma-result}-
\ref{eq:general-result}). 

The claimed non-perturbative formula Eq. (\ref{eq:axion Non-pert claim})
obtained from integral approach for the white noise background case
has almost same form as the one obtained in domain-like approach Eq.
\ref{eq:Grossma-result}. It is not surprised because the magnetic
field direction among different domains are random and in-correlated,
thus it is essentially good to use a coarse-grained approximation
for a large amount of magnetic domains as a white noise, by taking
the white noise length scale $L$ the same value as domain size $L_{dom}$
(i.e. same as the the magnetic coherence length $\lambda_{B}$). Regarding
the white noise, the microscopic structure within $\lambda_{B}$ region
is erased, where correlation collapses into the $\delta$-spike form.
While the microscopic structure of domain-like model is approximated
as a constant, which allows it to capture the particle oscillation
within $\lambda_{B}$ region when $l_{osc}\ll L=\lambda_{B}$, rendering
a conversion suppression in weak mixing. Such oscillation fails to
be captured in white noise due to the $\delta$-correlation, where
the phase $e^{iAz}$ is lost (see specific calculation in Appendix
A). Indeed, as shown in Fig. \ref{Fig-white-noise}, the average conversion
probability from both approaches are within the same order at $l_{osc}\gtrsim L_{dom}=\lambda_{B}$,
whereas the domain-like result has a suppression when $l_{osc}\ll\lambda_{B}$. 

\begin{figure}
\includegraphics[scale=0.9]{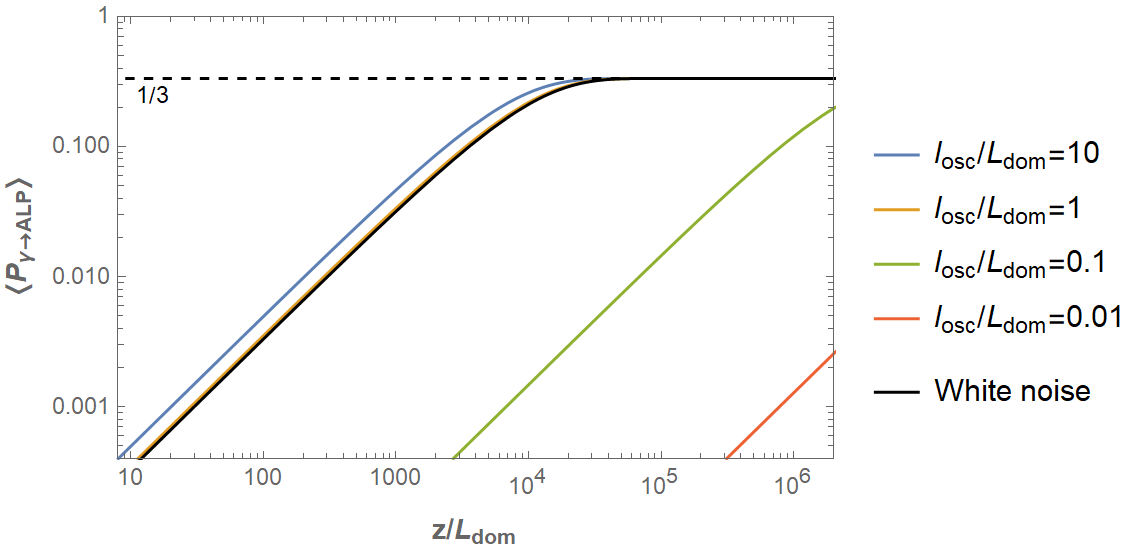}

\caption{The average conversion probability in the varying magnetic field modeled
in discretized domains with size $L_{dom}=\lambda_{B}$, and modeled
in white noise with $L=L_{dom}$. In sufficient long distance, the
average conversion probability from photon to ALP reaches to maximum
$1/3$. The conversion probability in the white noise case is around
the same as the domain-like case when $l_{osc}\gtrsim L_{dom}$, while
it is ``over-estimated'' than domain-like case when $l_{osc}\ll L_{dom}$.
We set $gBL_{dom}=10^{-2}$ to ensure $P_{dom}\ll1$.}

\label{Fig-white-noise}
\end{figure}

In short, the comparison to the non-perturbative formula obtained
from domain-like approach justifies our claimed closed form Eq. (\ref{eq:axion Non-pert claim})
resummed from the Taylor expansion Eq. \ref{eq:axion expan}, at least
when the oscillation length is around the same or larger then the
magnetic field coherent length $l_{osc}\gtrsim L=\lambda_{B}$. Furthermore,
it seems there is no mathematical inconsistency for the white noise
non-perturbative formula obtained from the integral approach, while
the formula obtained in domain-like approach is derived under assumption
$P_{dom}\ll1$. 

\section{Conclusion}

In this work, we performed the perturbation integral approach to study
the mixing system in a Gaussian white noise background, and found
that first several perturbation orders can be resummed into a closed
formula. We claimed such a closed formula is non-perturbative that
can be used in the strong coupling regime. Applied to the ALP-photon
mixing case, our claimed non-perturbative formula has same form (up
to an unimportant prefactor in the exponential) as the one obtained
in the domain-like treatment on the random varying magnetic field
when $l_{osc}\gtrsim\lambda_{B}$. In the white noise case, the conversion
probability does not depends on the mass terms of mixing particles
(e.g. $\varDelta_{\gamma}$, $\varDelta_{a}$ etc.) due to the $\delta$-spike
erasing the microscopic structure within the magnetic coherent region,
rendering a over-estimation than domain-like result when $l_{osc}\ll\lambda_{B}$. 

For the white noise, the $\delta$-function of its two-point correlation
function can much simplify the calculation, making it possible to
find out the resummed formula from first several order expressions.
Regarding the general spectrum of the Gaussian random magnetic field,
the perturbation expansion to high order is a challenge and it is
not sure if there can also exist some closed formula. 
Interest in ALP conversion is driven by the unexplained ARCADE-2 anomaly and its possible correlation with EDGES, as reported in Ref.\cite{Addazi:2024mii}.
Moreover, ALPs relevant to photon mixing may be associated with significant dark matter inhomogeneities and the formation of primordial black holes ~\cite{Khlopov:2002,Rubin:2001,Khlopov:2005}.

\section*{Appendix A}

\label{sec:Appendix-A}

In the appendix, we explicitly show the derivation of the perturbation
expansion Eq. (\ref{eq:ab con expansion}) and Eq. (\ref{eq:axion expan}).
Using Eqs. (\ref{eq:ab V}-\ref{eq:U-dyson}), we obtain the first
order $\sim B_{rms}^{2}$ as
\begin{eqnarray}
\left\langle \widetilde{U}_{12}\widetilde{U}_{12}^{*}\right\rangle ^{(2)} & = & \int_{0}^{z}dz_{1}\int_{0}^{z}dz_{2}\left\langle B(z_{1})B(z_{2})\right\rangle e^{iAz_{1}}e^{-iAz_{2}}\nonumber \\
 & = & LB_{rms}^{2}\int_{0}^{z}dz_{1}\int_{0}^{z}dz_{2}\delta(z_{1}-z_{2})e^{iAz_{1}}e^{-iAz_{2}}\nonumber \\
 & = & LB_{rms}^{2}z,
\end{eqnarray}
where $A=\Delta_{a}-\Delta_{b}$. The second order $\sim B_{rms}^{4}$
is{\small
\begin{eqnarray}
\left\langle \widetilde{U}_{12}\widetilde{U}_{12}^{*}\right\rangle ^{(4)} & = & -\int_{0}^{z}dz_{1}\int_{0}^{z}dz_{2}\int_{0}^{z_{2}}dz_{3}\int_{0}^{z_{3}}dz_{4}\left\langle B(z_{1})B(z_{2})B(z_{3})B(z_{4})\right\rangle e^{iAz_{1}}e^{-iAz_{2}}e^{iAz_{3}}e^{-iAz_{4}}\nonumber \\
 &  & -\int_{0}^{z}dz_{1}\int_{0}^{z_{1}}dz_{2}\int_{0}^{z_{2}}dz_{3}\int_{0}^{z}dz_{4}\left\langle B(z_{1})B(z_{2})B(z_{3})B(z_{4})\right\rangle e^{iAz_{1}}e^{-iAz_{2}}e^{iAz_{3}}e^{-iAz_{4}}\nonumber \\
 & = & -L^{2}B_{rms}^{4}\int_{0}^{z}dz_{1}\int_{0}^{z}dz_{2}\int_{0}^{z_{2}}dz_{3}\int_{0}^{z_{3}}dz_{4}\delta(z_{1}-z_{2})\delta(z_{3}-z_{4})\left[\rightarrow\frac{z^{2}}{4}\right]\nonumber \\
 &  & -L^{2}B_{rms}^{4}\int_{0}^{z}dz_{1}\int_{0}^{z}dz_{2}\int_{0}^{z_{2}}dz_{3}\int_{0}^{z_{3}}dz_{4}\delta(z_{1}-z_{3})\delta(z_{2}-z_{4})e^{2iAz_{1}}e^{-2iAz_{2}}\left[\rightarrow0\right]\nonumber \\
 &  & -L^{2}B_{rms}^{4}\int_{0}^{z}dz_{1}\int_{0}^{z}dz_{2}\int_{0}^{z_{2}}dz_{3}\int_{0}^{z_{3}}dz_{4}\delta(z_{1}-z_{4})\delta(z_{2}-z_{3})\left[\rightarrow\frac{z^{2}}{4}\right]\nonumber \\
 &  & -L^{2}B_{rms}^{4}\int_{0}^{z}dz_{1}\int_{0}^{z_{1}}dz_{2}\int_{0}^{z_{2}}dz_{3}\int_{0}^{z}dz_{4}\delta(z_{1}-z_{2})\delta(z_{3}-z_{4})\left[\rightarrow\frac{z^{2}}{4}\right]\nonumber \\
 &  & -L^{2}B_{rms}^{4}\int_{0}^{z}dz_{1}\int_{0}^{z_{1}}dz_{2}\int_{0}^{z_{2}}dz_{3}\int_{0}^{z}dz_{4}\delta(z_{1}-z_{3})\delta(z_{2}-z_{4})e^{2iAz_{1}}e^{-2iAz_{2}}\left[\rightarrow0\right]\nonumber \\
 &  & -L^{2}B_{rms}^{4}\int_{0}^{z}dz_{1}\int_{0}^{z_{1}}dz_{2}\int_{0}^{z_{2}}dz_{3}\int_{0}^{z}dz_{4}\delta(z_{1}-z_{4})\delta(z_{2}-z_{3})\left[\rightarrow\frac{z^{2}}{4}\right]\nonumber \\
 & = & -L^{2}B_{rms}^{4}z^{2}.
\end{eqnarray}
}It is crucial to mention that some $\delta$-functions lead to vanishing
integrals, while others not. In equation $[...]$ denotes the integral
result of the corresponding $\delta$-function combination. The third
order $\sim B_{rms}^{6}$ is{\small
\begin{eqnarray*}
\left\langle \widetilde{U}_{12}\widetilde{U}_{12}^{*}\right\rangle ^{(6)} & = & \int_{0}^{z}dz_{1}\int_{0}^{z}dz_{2}\int_{0}^{z_{2}}dz_{3}\int_{0}^{z_{3}}dz_{4}\int_{0}^{z_{4}}dz_{5}\int_{0}^{z_{5}}dz_{6}\\
 &  & \times\left\langle B(z_{1})B(z_{2})B(z_{3})B(z_{4})B(z_{5})B(z_{6})\right\rangle e^{iAz_{1}}e^{-iAz_{2}}e^{iAz_{3}}e^{-iAz_{4}}e^{iAz_{5}}e^{-iAz_{6}}\\
 &  & +\int_{0}^{z}dz_{1}\int_{0}^{z_{1}}dz_{2}\int_{0}^{z_{2}}dz_{3}\int_{0}^{z}dz_{4}\int_{0}^{z_{4}}dz_{5}\int_{0}^{z_{5}}dz_{6}\\
 &  & \times\left\langle B(z_{1})B(z_{2})B(z_{3})B(z_{4})B(z_{5})B(z_{6})\right\rangle e^{iAz_{1}}e^{-iAz_{2}}e^{iAz_{3}}e^{-iAz_{4}}e^{iAz_{5}}e^{-iAz_{6}}\\
 &  & +\int_{0}^{z}dz_{1}\int_{0}^{z_{1}}dz_{2}\int_{0}^{z_{2}}dz_{3}\int_{0}^{z_{3}}dz_{4}\int_{0}^{z_{4}}dz_{5}\int_{0}^{z}dz_{6}\\
 &  & \times\left\langle B(z_{1})B(z_{2})B(z_{3})B(z_{4})B(z_{5})B(z_{6})\right\rangle e^{iAz_{1}}e^{-iAz_{2}}e^{iAz_{3}}e^{-iAz_{4}}e^{iAz_{5}}e^{-iAz_{6}}
\end{eqnarray*}
(continue)
\begin{eqnarray}
 & = & L^{3}B_{rms}^{6}\int_{0}^{z}dz_{1}\int_{0}^{z}dz_{2}\int_{0}^{z_{2}}dz_{3}\int_{0}^{z_{3}}dz_{4}\int_{0}^{z_{4}}dz_{5}\int_{0}^{z_{5}}dz_{6}e^{iAz_{1}}e^{-iAz_{2}}e^{iAz_{3}}e^{-iAz_{4}}e^{iAz_{5}}e^{-iAz_{6}}\nonumber \\
 &  & \times\left(\delta(z_{1}-z_{2})\delta(z_{3}-z_{4})\delta(z_{5}-z_{6})\left[\rightarrow\frac{z^{3}}{24}\right]+\delta(z_{1}-z_{2})\delta(z_{3}-z_{5})\delta(z_{4}-z_{6})\left[\rightarrow0\right]\right.\nonumber \\
 &  & +\delta(z_{1}-z_{2})\delta(z_{3}-z_{6})\delta(z_{4}-z_{5})\left[\rightarrow0\right]+\delta(z_{1}-z_{3})\delta(z_{2}-z_{4})\delta(z_{5}-z_{6})\left[\rightarrow0\right]\nonumber \\
 &  & +\delta(z_{1}-z_{3})\delta(z_{2}-z_{5})\delta(z_{4}-z_{6})\left[\rightarrow0\right]+\delta(z_{1}-z_{3})\delta(z_{2}-z_{6})\delta(z_{4}-z_{5})\left[\rightarrow0\right]\nonumber \\
 &  & +\delta(z_{1}-z_{4})\delta(z_{2}-z_{3})\delta(z_{5}-z_{6})\left[\rightarrow\frac{z^{3}}{24}\right]+\delta(z_{1}-z_{4})\delta(z_{2}-z_{5})\delta(z_{3}-z_{6})\left[\rightarrow0\right]\nonumber \\
 &  & +\delta(z_{1}-z_{4})\delta(z_{2}-z_{6})\delta(z_{3}-z_{5})\left[\rightarrow0\right]+\delta(z_{1}-z_{5})\delta(z_{2}-z_{3})\delta(z_{4}-z_{6})\left[\rightarrow0\right]\nonumber \\
 &  & +\delta(z_{1}-z_{5})\delta(z_{2}-z_{4})\delta(z_{3}-z_{6})\left[\rightarrow0\right]+\delta(z_{1}-z_{5})\delta(z_{2}-z_{6})\delta(z_{3}-z_{4})\left[\rightarrow0\right]\nonumber \\
 &  & +\delta(z_{1}-z_{6})\delta(z_{2}-z_{3})\delta(z_{4}-z_{5})\left[\rightarrow\frac{z^{3}}{24}\right]+\delta(z_{1}-z_{6})\delta(z_{2}-z_{4})\delta(z_{3}-z_{5})\left[\rightarrow0\right]\nonumber \\
 &  & \left.+\delta(z_{1}-z_{6})\delta(z_{2}-z_{5})\delta(z_{3}-z_{4})\left[\rightarrow0\right]\right)\nonumber \\
 &  & +L^{3}B_{rms}^{6}\int_{0}^{z}dz_{1}\int_{0}^{z_{1}}dz_{2}\int_{0}^{z_{2}}dz_{3}\int_{0}^{z}dz_{4}\int_{0}^{z_{4}}dz_{5}\int_{0}^{z_{5}}dz_{6}e^{iAz_{1}}e^{-iAz_{2}}e^{iAz_{3}}e^{-iAz_{4}}e^{iAz_{5}}e^{-iAz_{6}}\nonumber \\
 &  & \times\left(\delta(z_{1}-z_{2})\delta(z_{3}-z_{4})\delta(z_{5}-z_{6})\left[\rightarrow\frac{z^{3}}{24}\right]+\delta(z_{1}-z_{2})\delta(z_{3}-z_{5})\delta(z_{4}-z_{6})\left[\rightarrow0\right]\right.\nonumber \\
 &  & +\delta(z_{1}-z_{2})\delta(z_{3}-z_{6})\delta(z_{4}-z_{5})\left[\rightarrow\frac{2z^{3}}{24}\right]+\delta(z_{1}-z_{3})\delta(z_{2}-z_{4})\delta(z_{5}-z_{6})\left[\rightarrow0\right]\nonumber \\
 &  & +\delta(z_{1}-z_{3})\delta(z_{2}-z_{5})\delta(z_{4}-z_{6})\left[\rightarrow0\right]+\delta(z_{1}-z_{3})\delta(z_{2}-z_{6})\delta(z_{4}-z_{5})\left[\rightarrow0\right]\nonumber \\
 &  & +\delta(z_{1}-z_{4})\delta(z_{2}-z_{3})\delta(z_{5}-z_{6})\left[\rightarrow\frac{2z^{3}}{24}\right]+\delta(z_{1}-z_{4})\delta(z_{2}-z_{5})\delta(z_{3}-z_{6})\left[\rightarrow\frac{4z^{3}}{24}\right]\nonumber \\
 &  & +\delta(z_{1}-z_{4})\delta(z_{2}-z_{6})\delta(z_{3}-z_{5})\left[\rightarrow0\right]+\delta(z_{1}-z_{5})\delta(z_{2}-z_{3})\delta(z_{4}-z_{6})\left[\rightarrow0\right]\nonumber \\
 &  & +\delta(z_{1}-z_{5})\delta(z_{2}-z_{4})\delta(z_{3}-z_{6})\left[\rightarrow0\right]+\delta(z_{1}-z_{5})\delta(z_{2}-z_{6})\delta(z_{3}-z_{4})\left[\rightarrow0\right]\nonumber \\
 &  & +\delta(z_{1}-z_{6})\delta(z_{2}-z_{3})\delta(z_{4}-z_{5})\left[\rightarrow\frac{z^{3}}{24}\right]+\delta(z_{1}-z_{6})\delta(z_{2}-z_{4})\delta(z_{3}-z_{5})\left[\rightarrow0\right]\nonumber \\
 &  & \left.+\delta(z_{1}-z_{6})\delta(z_{2}-z_{5})\delta(z_{3}-z_{4})\left[\rightarrow0\right]\right)\nonumber \\
 &  & +L^{3}B_{rms}^{6}\int_{0}^{z}dz_{1}\int_{0}^{z_{1}}dz_{2}\int_{0}^{z_{2}}dz_{3}\int_{0}^{z_{3}}dz_{4}\int_{0}^{z_{4}}dz_{5}\int_{0}^{z}dz_{6}e^{iAz_{1}}e^{-iAz_{2}}e^{iAz_{3}}e^{-iAz_{4}}e^{iAz_{5}}e^{-iAz_{6}}\nonumber \\
 &  & \times\left(\delta(z_{1}-z_{2})\delta(z_{3}-z_{4})\delta(z_{5}-z_{6})\left[\rightarrow\frac{z^{3}}{24}\right]+\delta(z_{1}-z_{2})\delta(z_{3}-z_{5})\delta(z_{4}-z_{6})\left[\rightarrow0\right]\right.\nonumber \\
 &  & +\delta(z_{1}-z_{2})\delta(z_{3}-z_{6})\delta(z_{4}-z_{5})\left[\rightarrow\frac{z^{3}}{24}\right]+\delta(z_{1}-z_{3})\delta(z_{2}-z_{4})\delta(z_{5}-z_{6})\left[\rightarrow0\right]\nonumber \\
 &  & +\delta(z_{1}-z_{3})\delta(z_{2}-z_{5})\delta(z_{4}-z_{6})\left[\rightarrow0\right]+\delta(z_{1}-z_{3})\delta(z_{2}-z_{6})\delta(z_{4}-z_{5})\left[\rightarrow0\right]\nonumber \\
 &  & +\delta(z_{1}-z_{4})\delta(z_{2}-z_{3})\delta(z_{5}-z_{6})\left[\rightarrow0\right]+\delta(z_{1}-z_{4})\delta(z_{2}-z_{5})\delta(z_{3}-z_{6})\left[\rightarrow0\right]\nonumber \\
 &  & +\delta(z_{1}-z_{4})\delta(z_{2}-z_{6})\delta(z_{3}-z_{5})\left[\rightarrow0\right]+\delta(z_{1}-z_{5})\delta(z_{2}-z_{3})\delta(z_{4}-z_{6})\left[\rightarrow0\right]\nonumber \\
 &  & +\delta(z_{1}-z_{5})\delta(z_{2}-z_{4})\delta(z_{3}-z_{6})\left[\rightarrow0\right]+\delta(z_{1}-z_{5})\delta(z_{2}-z_{6})\delta(z_{3}-z_{4})\left[\rightarrow0\right]\nonumber \\
 &  & +\delta(z_{1}-z_{6})\delta(z_{2}-z_{3})\delta(z_{4}-z_{5})\left[\rightarrow\frac{z^{3}}{24}\right]+\delta(z_{1}-z_{6})\delta(z_{2}-z_{4})\delta(z_{3}-z_{5})\left[\rightarrow0\right]\nonumber \\
 &  & \left.+\delta(z_{1}-z_{6})\delta(z_{2}-z_{5})\delta(z_{3}-z_{4})\left[\rightarrow0\right]\right)\nonumber \\
 & = & \frac{2}{3}L^{3}B_{rms}^{6}z^{3},\label{eq:U6 appen}
\end{eqnarray}
For the }forth order $\sim B_{rms}^{8}$, 
\begin{eqnarray}
\left\langle \widetilde{U}_{12}\widetilde{U}_{12}^{*}\right\rangle ^{(8)} & = & -\int_{0}^{z}dz_{1}\int_{0}^{z}dz_{2}\int_{0}^{z_{2}}dz_{3}\int_{0}^{z_{3}}dz_{4}\int_{0}^{z_{4}}dz_{5}\int_{0}^{z_{5}}dz_{6}\int_{0}^{z_{6}}dz_{7}\int_{0}^{z_{7}}dz_{8}\nonumber \\
 &  & \times\left\langle B(z_{1})B(z_{2})B(z_{3})B(z_{4})B(z_{5})B(z_{6})B(z_{7})B(z_{8})\right\rangle \nonumber \\
 &  & -\int_{0}^{z}dz_{1}\int_{0}^{z_{1}}dz_{2}\int_{0}^{z_{2}}dz_{3}\int_{0}^{z}dz_{4}\int_{0}^{z_{4}}dz_{5}\int_{0}^{z_{5}}dz_{6}\int_{0}^{z_{6}}dz_{7}\int_{0}^{z_{7}}dz_{8}\nonumber \\
 &  & \times\left\langle B(z_{1})B(z_{2})B(z_{3})B(z_{4})B(z_{5})B(z_{6})B(z_{7})B(z_{8})\right\rangle \nonumber \\
 &  & +h.c.\nonumber \\
 & = & -L^{4}B_{rms}^{8}\left(\frac{z^{4}}{192}\times4+\frac{z^{4}}{192}\times28\right)+h.c.\;part\nonumber \\
 & = & -\frac{1}{3}L^{4}B_{rms}^{8}z^{4},
\end{eqnarray}
where we have used Wolfram Mathmatica. Collecting above different
orders together, we obtain Eq. (\ref{eq:ab con expansion}).

To obtain perturbation expansion Eq. (\ref{eq:axion expan}) in the
ALP-photon mixing, we first write down the explicit expressions of
$\widetilde{U}_{12}$ and $\widetilde{U}_{13}$: {\small
\begin{eqnarray}
\widetilde{U}_{12}(z) & = & (-i)\int_{0}^{z}dz_{1}\left(g_{a\gamma}B_{x}(z_{1})e^{iAz_{1}}\right)\nonumber \\
 &  & +(-i)^{3}\int_{0}^{z}dz_{1}\int_{0}^{z_{1}}dz_{2}\int_{0}^{z_{2}}dz_{3}g_{a\gamma}^{3}\left(B_{x}(z_{1})B_{x}(z_{2})B_{x}(z_{3})+B_{y}(z_{1})B_{y}(z_{2})B_{x}(z_{3})\right)e^{iAz_{1}}e^{-iAz_{2}}e^{iAz_{3}}\nonumber \\
 &  & +(-i)^{5}\int_{0}^{z}dz_{1}\int_{0}^{z_{1}}dz_{2}\int_{0}^{z_{2}}dz_{3}\int_{0}^{z_{3}}dz_{4}\int_{0}^{z_{4}}dz_{5}g_{a\gamma}^{5}e^{iAz_{1}}e^{-iAz_{2}}e^{iAz_{3}}e^{-iAz_{4}}e^{iAz_{5}}\nonumber \\
 &  & \times\left(B_{x}(z_{1})B_{x}(z_{2})B_{x}(z_{3})B_{x}(z_{4})B_{x}(z_{5})+B_{y}(z_{1})B_{y}(z_{2})B_{x}(z_{3})B_{x}(z_{4})B_{x}(z_{5})\right.\nonumber \\
 &  & \left.+B_{x}(z_{1})B_{x}(z_{2})B_{y}(z_{3})B_{y}(z_{4})B_{x}(z_{5})+B_{y}(z_{1})B_{y}(z_{2})B_{y}(z_{3})B_{y}(z_{4})B_{x}(z_{5})\right)\nonumber \\
 &  & +o(g_{a\gamma}^{7}),\\
\widetilde{U}_{13}(z) & = & (-i)\int_{0}^{z}dz_{1}\left(g_{a\gamma}B_{y}(z_{1})e^{iAz_{1}}\right)\nonumber \\
 &  & +(-i)^{3}\int_{0}^{z}dz_{1}\int_{0}^{z_{1}}dz_{2}\int_{0}^{z_{2}}dz_{3}g^{3}\left(B_{x}(z_{1})B_{x}(z_{2})B_{y}(z_{3})+B_{y}(z_{1})B_{y}(z_{2})B_{y}(z_{3})\right)e^{iAz_{1}}e^{-iAz_{2}}e^{iAz_{3}}\nonumber \\
 &  & +(-i)^{5}\int_{0}^{z}dz_{1}\int_{0}^{z_{1}}dz_{2}\int_{0}^{z_{2}}dz_{3}\int_{0}^{z_{3}}dz_{4}\int_{0}^{z_{4}}dz_{5}g_{a\gamma}^{5}e^{iAz_{1}}e^{-iAz_{2}}e^{iAz_{3}}e^{-iAz_{4}}e^{iAz_{5}}\nonumber \\
 &  & \times\left(B_{x}(z_{1})B_{x}(z_{2})B_{x}(z_{3})B_{x}(z_{4})B_{y}(z_{5})+B_{y}(z_{1})B_{y}(z_{2})B_{x}(z_{3})B_{x}(z_{4})B_{y}(z_{5})\right.\nonumber \\
 &  & \left.+B_{x}(z_{1})B_{x}(z_{2})B_{y}(z_{3})B_{y}(z_{4})B_{y}(z_{5})+B_{y}(z_{1})B_{y}(z_{2})B_{y}(z_{3})B_{y}(z_{4})B_{y}(z_{5})\right)\nonumber \\
 &  & +o(g_{a\gamma}^{7}).
\end{eqnarray}
where} $A=\Delta_{ALP}-\Delta_{\gamma}$. In addition, due to the
symmetry of $V$ and the magnetic field correlation in x- and y- directions,
we actually have $|\widetilde{U}_{12}|^{2}=|\widetilde{U}_{13}|^{2}$,
thus it is suffice to calculate only $\widetilde{U}_{12}$. The first
order $\sim g_{a\gamma}^{2}$ is
\begin{eqnarray}
\left\langle \widetilde{U}_{12}\widetilde{U}_{12}^{*}\right\rangle ^{(2)} & = & g_{a\gamma}^{2}\int_{0}^{z}dz_{1}\int_{0}^{z}dz_{2}\left\langle B_{x}(z_{1})B_{x}(z_{2})\right\rangle e^{iAz_{1}}e^{-iAz_{2}}\nonumber \\
 & = & Lg_{a\gamma}^{2}\int_{0}^{z}dz_{1}\int_{0}^{z}dz_{2}\frac{1}{3}B_{rms}^{2}\delta(z_{1}-z_{2})e^{iAz_{1}}e^{-iAz_{2}}\nonumber \\
 & = & \frac{1}{3}g_{a\gamma}^{2}LB_{rms}^{2}z.
\end{eqnarray}
The second order $\sim g_{a\gamma}^{4}$ is {\small
\begin{eqnarray}
\left\langle \widetilde{U}_{12}\widetilde{U}_{12}^{*}\right\rangle ^{(4)} & = & -g_{a\gamma}^{4}\int_{0}^{z}dz_{1}\int_{0}^{z}dz_{2}\int_{0}^{z_{2}}dz_{3}\int_{0}^{z_{3}}dz_{4}e^{iAz_{1}}e^{-iAz_{2}}e^{iAz_{3}}e^{-iAz_{4}}\nonumber \\
 &  & \times\left(\left\langle B_{x}(z_{1})B_{x}(z_{2})B_{x}(z_{3})B_{x}(z_{4})\right\rangle +\left\langle B_{x}(z_{1})B_{y}(z_{2})B_{y}(z_{3})B_{x}(z_{4})\right\rangle \right)+h.c.\nonumber \\
 & = & -2\times\frac{1}{9}B_{rms}^{4}L^{4}g_{a\gamma}^{4}\int_{0}^{z}dz_{1}\int_{0}^{z}dz_{2}\int_{0}^{z_{2}}dz_{3}\int_{0}^{z_{3}}dz_{4}e^{iAz_{1}}e^{-iAz_{2}}e^{iAz_{3}}e^{-iAz_{4}}\nonumber \\
 &  & \times\left(\delta(z_{1}-z_{2})\delta(z_{3}-z_{4})\left[\rightarrow\frac{z^{2}}{4}\right]+\delta(z_{1}-z_{3})\delta(z_{2}-z_{4})\left[\rightarrow0\right]\right.\nonumber \\
 &  & \left.+\delta(z_{1}-z_{4})\delta(z_{2}-z_{3})\left[\rightarrow\frac{z^{2}}{4}\right]+\delta(z_{1}-z_{4})\delta(z_{2}-z_{3})\left[\rightarrow\frac{z^{2}}{4}\right]\right)\nonumber \\
 & = & -\frac{1}{6}g_{a\gamma}^{4}L^{2}B_{rms}^{4}z^{2}.
\end{eqnarray}
}The six order $\sim g_{a\gamma}^{6}$ is {\small
\begin{eqnarray*}
\left\langle \widetilde{U}_{12}\widetilde{U}_{12}^{*}\right\rangle ^{(6)} & = & g_{a\gamma}^{6}\int_{0}^{z}dz_{1}\int_{0}^{z_{1}}dz_{2}\int_{0}^{z_{2}}dz_{3}\int_{0}^{z_{3}}dz_{4}\int_{0}^{z_{4}}dz_{5}\int_{0}^{z}dz_{6}e^{iAz_{1}}e^{-iAz_{2}}e^{iAz_{3}}e^{-iAz_{4}}e^{iAz_{5}}e^{-iAz_{6}}\\
 &  & \times\left(B_{x}(z_{1})B_{x}(z_{2})B_{x}(z_{3})B_{x}(z_{4})B_{x}(z_{5})B_{x}(z_{6})+B_{y}(z_{1})B_{y}(z_{2})B_{x}(z_{3})B_{x}(z_{4})B_{x}(z_{5})B_{x}(z_{6})\right.\\
 &  & \left.+B_{x}(z_{1})B_{x}(z_{2})B_{y}(z_{3})B_{y}(z_{4})B_{x}(z_{5})B_{x}(z_{6})+B_{y}(z_{1})B_{y}(z_{2})B_{y}(z_{3})B_{y}(z_{4})B_{x}(z_{5})B_{x}(z_{6})\right)+h.c.\\
 &  & +g_{a\gamma}^{6}\int_{0}^{z}dz_{1}\int_{0}^{z_{1}}dz_{2}\int_{0}^{z_{2}}dz_{3}\int_{0}^{z}dz_{4}\int_{0}^{z_{4}}dz_{5}\int_{0}^{z_{5}}dz_{6}e^{iAz_{1}}e^{-iAz_{2}}e^{iAz_{3}}e^{-iAz_{4}}e^{iAz_{5}}e^{-iAz_{6}}\\
 &  & \times\left(B_{x}(z_{1})B_{x}(z_{2})B_{x}(z_{3})B_{x}(z_{4})B_{x}(z_{5})B_{x}(z_{6})+B_{x}(z_{1})B_{x}(z_{2})B_{x}(z_{3})B_{y}(z_{4})B_{y}(z_{5})B_{x}(z_{6})\right.\\
 &  & \left.+B_{y}(z_{1})B_{y}(z_{2})B_{x}(z_{3})B_{x}(z_{4})B_{x}(z_{5})B_{x}(z_{6})+B_{y}(z_{1})B_{y}(z_{2})B_{x}(z_{3})B_{y}(z_{4})B_{y}(z_{5})B_{x}(z_{6})\right)
\end{eqnarray*}
}(continue){\small
\begin{eqnarray}
 & = & g_{a\gamma}^{6}\int_{0}^{z}dz_{1}\int_{0}^{z_{1}}dz_{2}\int_{0}^{z_{2}}dz_{3}\int_{0}^{z_{3}}dz_{4}\int_{0}^{z_{4}}dz_{5}\int_{0}^{z}dz_{6}e^{iAz_{1}}e^{-iAz_{2}}e^{iAz_{3}}e^{-iAz_{4}}e^{iAz_{5}}e^{-iAz_{6}}\nonumber \\
 &  & \times\left(\left\langle B_{x}(z_{1})B_{x}(z_{2})B_{x}(z_{3})B_{x}(z_{4})B_{x}(z_{5})B_{x}(z_{6})\right\rangle +\left\langle B_{y}(z_{1})B_{y}(z_{2})B_{x}(z_{3})B_{x}(z_{4})B_{x}(z_{5})B_{x}(z_{6})\right\rangle \right.\nonumber \\
 &  & \left.+\left\langle B_{x}(z_{1})B_{x}(z_{2})B_{y}(z_{3})B_{y}(z_{4})B_{x}(z_{5})B_{x}(z_{6})\right\rangle +\left\langle B_{y}(z_{1})B_{y}(z_{2})B_{y}(z_{3})B_{y}(z_{4})B_{x}(z_{5})B_{x}(z_{6})\right\rangle \right)+h.c.\nonumber \\
 &  & +g_{a\gamma}^{6}\int_{0}^{z}dz_{1}\int_{0}^{z_{1}}dz_{2}\int_{0}^{z_{2}}dz_{3}\int_{0}^{z}dz_{4}\int_{0}^{z_{4}}dz_{5}\int_{0}^{z_{5}}dz_{6}e^{iAz_{1}}e^{-iAz_{2}}e^{iAz_{3}}e^{-iAz_{4}}e^{iAz_{5}}e^{-iAz_{6}}\nonumber \\
 &  & \times\left(\left\langle B_{x}(z_{1})B_{x}(z_{2})B_{x}(z_{3})B_{x}(z_{4})B_{x}(z_{5})B_{x}(z_{6})\right\rangle +\left\langle B_{x}(z_{1})B_{x}(z_{2})B_{x}(z_{3})B_{y}(z_{4})B_{y}(z_{5})B_{x}(z_{6})\right\rangle \right.\nonumber \\
 &  & \left.+\left\langle B_{y}(z_{1})B_{y}(z_{2})B_{x}(z_{3})B_{x}(z_{4})B_{x}(z_{5})B_{x}(z_{6})\right\rangle +\left\langle B_{y}(z_{1})B_{y}(z_{2})B_{x}(z_{3})B_{y}(z_{4})B_{y}(z_{5})B_{x}(z_{6})\right\rangle \right)\nonumber \\
 & = & 2\times\frac{1}{27}g_{a\gamma}^{6}\int_{0}^{z}dz_{1}\int_{0}^{z_{1}}dz_{2}\int_{0}^{z_{2}}dz_{3}\int_{0}^{z_{3}}dz_{4}\int_{0}^{z_{4}}dz_{5}\int_{0}^{z}dz_{6}e^{iAz_{1}}e^{-iAz_{2}}e^{iAz_{3}}e^{-iAz_{4}}e^{iAz_{5}}e^{-iAz_{6}}\nonumber \\
 &  & \times\left\langle B_{x}(z_{1})B_{x}(z_{2})B_{x}(z_{3})B_{x}(z_{4})B_{x}(z_{5})B_{x}(z_{6})\right\rangle \left[\rightarrow\frac{3z^{3}}{24}L^{3}B_{rms}^{6}\right]\nonumber \\
 &  & +2\times\frac{1}{27}L^{3}B_{rms}^{6}g_{a\gamma}^{6}\int_{0}^{z}dz_{1}\int_{0}^{z_{1}}dz_{2}\int_{0}^{z_{2}}dz_{3}\int_{0}^{z_{3}}dz_{4}\int_{0}^{z_{4}}dz_{5}\int_{0}^{z}dz_{6}e^{iAz_{1}}e^{-iAz_{2}}e^{iAz_{3}}e^{-iAz_{4}}e^{iAz_{5}}e^{-iAz_{6}}\nonumber \\
 &  & \left(\delta\left(z_{1}-z_{2}\right)\delta\left(z_{3}-z_{4}\right)\delta\left(z_{5}-z_{6}\right)\left[\rightarrow\frac{z^{3}}{24}\right]+\delta\left(z_{1}-z_{2}\right)\delta\left(z_{3}-z_{5}\right)\delta\left(z_{4}-z_{6}\right)\left[\rightarrow0\right]\right.\nonumber \\
 &  & +\delta\left(z_{1}-z_{2}\right)\delta\left(z_{3}-z_{6}\right)\delta\left(z_{4}-z_{5}\right)\left[\rightarrow\frac{z^{3}}{24}\right]+\delta\left(z_{3}-z_{4}\right)\delta\left(z_{1}-z_{2}\right)\delta\left(z_{5}-z_{6}\right)\left[\rightarrow\frac{z^{3}}{24}\right]\nonumber \\
 &  & +\delta\left(z_{3}-z_{4}\right)\delta\left(z_{1}-z_{5}\right)\delta\left(z_{2}-z_{6}\right)\left[\rightarrow0\right]+\delta\left(z_{3}-z_{4}\right)\delta\left(z_{1}-z_{6}\right)\delta\left(z_{2}-z_{5}\right)\left[\rightarrow0\right]\nonumber \\
 &  & +\delta\left(z_{5}-z_{6}\right)\delta\left(z_{1}-z_{2}\right)\delta\left(z_{3}-z_{4}\right)\left[\rightarrow\frac{z^{3}}{24}\right]+\delta\left(z_{5}-z_{6}\right)\delta\left(z_{1}-z_{3}\right)\delta\left(z_{2}-z_{4}\right)\left[\rightarrow0\right]\nonumber \\
 &  & \left.+\delta\left(z_{5}-z_{6}\right)\delta\left(z_{1}-z_{4}\right)\delta\left(z_{2}-z_{3}\right)\left[\rightarrow0\right]\right)\nonumber \\
 &  & +\frac{1}{27}g_{a\gamma}^{6}\int_{0}^{z}dz_{1}\int_{0}^{z_{1}}dz_{2}\int_{0}^{z_{2}}dz_{3}\int_{0}^{z}dz_{4}\int_{0}^{z_{4}}dz_{5}\int_{0}^{z_{5}}dz_{6}e^{iAz_{1}}e^{-iAz_{2}}e^{iAz_{3}}e^{-iAz_{4}}e^{iAz_{5}}e^{-iAz_{6}}\nonumber \\
 &  & \times\left\langle B_{x}(z_{1})B_{x}(z_{2})B_{x}(z_{3})B_{x}(z_{4})B_{x}(z_{5})B_{x}(z_{6})\right\rangle \left[\rightarrow\frac{10z^{3}}{24}L^{3}B_{rms}^{6}\right]\nonumber \\
 &  & +\frac{1}{27}L^{3}B_{rms}^{6}g_{a\gamma}^{6}\int_{0}^{z}dz_{1}\int_{0}^{z_{1}}dz_{2}\int_{0}^{z_{2}}dz_{3}\int_{0}^{z}dz_{4}\int_{0}^{z_{4}}dz_{5}\int_{0}^{z_{5}}dz_{6}e^{iAz_{1}}e^{-iAz_{2}}e^{iAz_{3}}e^{-iAz_{4}}e^{iAz_{5}}e^{-iAz_{6}}\nonumber \\
 &  & \left(\delta\left(z_{4}-z_{5}\right)\delta\left(z_{1}-z_{2}\right)\delta\left(z_{3}-z_{6}\right)\left[\rightarrow\frac{2z^{3}}{24}\right]+\delta\left(z_{4}-z_{5}\right)\delta\left(z_{1}-z_{3}\right)\delta\left(z_{2}-z_{6}\right)\left[\rightarrow0\right]\right.\nonumber \\
 &  & +\delta\left(z_{4}-z_{5}\right)\delta\left(z_{1}-z_{6}\right)\delta\left(z_{2}-z_{3}\right)\left[\rightarrow\frac{z^{3}}{24}\right]+\delta\left(z_{1}-z_{2}\right)\delta\left(z_{3}-z_{4}\right)\delta\left(z_{5}-z_{6}\right)\left[\rightarrow\frac{z^{3}}{24}\right]\nonumber \\
 &  & +\delta\left(z_{1}-z_{2}\right)\delta\left(z_{3}-z_{5}\right)\delta\left(z_{4}-z_{6}\right)\left[\rightarrow0\right]+\delta\left(z_{1}-z_{2}\right)\delta\left(z_{3}-z_{6}\right)\delta\left(z_{4}-z_{5}\right)\left[\rightarrow\frac{2z^{3}}{24}\right]\nonumber \\
 &  & +\delta\left(z_{3}-z_{6}\right)\delta\left(z_{1}-z_{2}\right)\delta\left(z_{4}-z_{5}\right)\left[\rightarrow\frac{2z^{3}}{24}\right]+\delta\left(z_{3}-z_{6}\right)\delta\left(z_{1}-z_{4}\right)\delta\left(z_{2}-z_{5}\right)\left[\rightarrow\frac{4z^{3}}{24}\right]\nonumber \\
 &  & \left.+\delta\left(z_{3}-z_{6}\right)\delta\left(z_{1}-z_{5}\right)\delta\left(z_{2}-z_{4}\right)\left[\rightarrow0\right]\right)\nonumber \\
 & = & \frac{1}{18}L^{3}B_{rms}^{6}g_{a\gamma}^{6}z^{3}.
\end{eqnarray}
}Note that the h.c. term is only with respect to the first type of
integral, namely to $\int_{0}^{z}dz_{1}\int_{0}^{z_{1}}dz_{2}\int_{0}^{z_{2}}dz_{3}\int_{0}^{z_{3}}dz_{4}\int_{0}^{z_{4}}dz_{5}\int_{0}^{z}dz_{6}$.
The integral result of the term $\left\langle B_{x}(z_{1})B_{x}(z_{2})...B_{x}(z_{6})\right\rangle $
can be directly referred from Eq. (\ref{eq:U6 appen}). Using $\mathcal{P}_{\gamma\rightarrow ALP}=\left\langle \widetilde{U}_{12}\widetilde{U}_{12}^{*}\right\rangle $
we obtain Eq. (\ref{eq:axion expan}).


\end{document}